\pdfoutput=1
\documentclass[twocolumn]{aastex701}

\usepackage{amsmath}

\newcommand{\kpar}{k_\parallel}
\newcommand{\kperp}{k_\perp}

\shorttitle{A-team removal from MWA drift-scan visibilities}
\shortauthors{Ghosh}

\begin{document}

\title{Removing bright A-team sources from MWA Phase II drift-scan visibilities with a delay-fringe-rate filter}

\author[orcid=0000-0002-8566-9955]{Abhik Ghosh}
\affiliation{Department of Physics, Banwarilal Bhalotia College, Asansol, West Bengal, Pin: 713303, India}
\email[show]{abhik.physicist@gmail.com}

\begin{abstract}
Bright off-axis radio sources are a leading systematic in 21-cm power-spectrum measurements with wide-field arrays. In the Murchison Widefield Array (MWA) Phase II drift scan of project G0031, Fornax~A dominates the foregrounds for pointing centres (PCs) at right ascension $\alpha \approx 22^\circ$--$70^\circ$. We adapt a delay-fringe-rate (DFR) source-subtraction filter to the compact MWA, where an off-axis source is separable in delay on only a few percent of the baselines. The shape of each source is fixed, and its apparent spectrum is fitted to every snapshot. We subtract five A-team sources (Fornax~A, Pictor~A, the Crab, Hydra~A and Cygnus~A) from all 163 PCs on ten nights (1391 snapshots). The fitted flux of Fornax~A follows the primary beam through the sidelobe, null and main lobe, peaking at $410 \pm 52$~Jy. Where Fornax~A is in the main lobe, it accounts for 75\% of the coherent power at $\kpar$ below 0.1 times the horizon limit and 91--92\% at 0.1--1.0 times the horizon; each of the other four sources accounts for at most 5\%. The fractions removed by individual sources add up to the total, to within 0.4 percentage points. Above the wedge the subtraction removes up to 5.6\% of the power, and the $\Delta^2$ upper limits improve by up to 25\% at $k \approx 0.9\,h$~Mpc$^{-1}$. Injection tests show that simulated signals with flat and $k^{-2}$ power spectra pass unchanged, to better than 0.01\% in the EoR window. 
\end{abstract}


\section{Introduction}\label{sec:intro}
The redshifted 21-cm line of neutral hydrogen traces the intergalactic medium through the Epoch of Reionization (EoR) \citep{Furlanetto2006}. Its fluctuations are four to five orders of magnitude fainter than the Galactic and extragalactic foregrounds \citep[e.g.,][]{Ghosh2012}, and current experiments set upper limits on the power spectrum \citep[e.g.,][]{Mertens2020,Trott2020,HERA2023}. Spectrally smooth foregrounds occupy a wedge-shaped region of the cylindrical $(\kperp,\kpar)$ power spectrum bounded by the horizon delay of each baseline, leaving a cleaner EoR window above it \citep{Datta2010,Vedantham2012,Morales2012,Parsons2012,Thyagarajan2013,Thyagarajan2015,LiuShaw2020}. Bright sources far from the phase centre are among the most damaging contaminants: their power sits near the top of the wedge, it is modulated by the chromatic primary beam, and errors in modelling them leak into the EoR window \citep{Pober2016,Barry2019}.

For the Murchison Widefield Array \citep[MWA;][]{Tingay2013,Wayth2018} observing the southern EoR fields, the most troublesome of these are the A-team radio galaxies Fornax~A ($\approx 750$~Jy at 154~MHz, $\approx 1^\circ$ across; \citealt{McKinley2015}) and Pictor~A, which have motivated dedicated modelling and peeling efforts \citep{Line2020}. Removing them usually requires a direction-dependent (DD) calibration with an accurate sky and beam model \citep{Smirnov2011}. Bright sources can be peeled, i.e.\ calibrated in their own direction and subtracted \citep{Noordam2004,Intema2009}; the sky can be divided into facets, each self-calibrated \citep{vanWeeren2016}; DD gains can be solved for many directions simultaneously \citep{Kazemi2011,Smirnov2015,Tasse2018}; and very bright sources far from the field can be modelled and subtracted, or demixed, separately \citep{vanderTol2007,deGasperin2019}. These methods need accurate source and beam models and many free parameters, and DD calibration can suppress the faint 21-cm signal or raise the noise \citep{Patil2016,Sardarabadi2019,Mevius2022}.

The MWA Phase~II drift-scan observations of project G0031 were analysed with the Tracking Tapered Gridded Estimator \citep[TTGE;][]{Choudhuri2014,Choudhuri2016} in a series of papers \citep{Chatterjee2024,Elahi2025,Sarkar2026}. In that approach each 2-min snapshot defines a pointing centre (PC); the visibilities of each PC are phased to a fixed tracking centre, tapered and combined coherently over nights. \citet{Sarkar2026} find that Fornax~A dominates the angular power spectrum for PCs at $\alpha \approx 22^\circ$--$70^\circ$, and those PCs do not enter their final limits. Recovering them would increase the usable data, and a visibility-level removal of the bright sources is a natural pre-processing step for that analysis or any other.

Filters in delay and fringe rate have been used to isolate bright sources for calibration \citep{Parsons2009}, to weight the sky in power-spectrum analyses \citep{Parsons2016}, to remove instrumental systematics \citep{Kern2019} and to suppress smooth foregrounds \citep{EwallWice2021}. \citet{BanerjeeDFR} used a delay-fringe-rate filter (in preparation) to subtract bright off-axis sources from uGMRT Band~3 data, where the kilometre-scale baselines separate such sources from the field on almost every baseline. In this paper we describe a delay-fringe-rate (DFR) filter for this purpose and its adaptation to the compact MWA array. The method uses the fact that, on a given baseline, a source far from the field appears at a different delay and fringe rate from the field itself; where these differ by more than the resolution, the source can be isolated and its spectrum measured without modelling the rest of the sky. On the compact Phase~II array this separation is available on only a small fraction of the baselines, and we combine it with an extended-source shape model and a direct fit against a model of the field. We apply the filter to five A-team sources in every snapshot of the G0031 drift scan and quantify, source by source and PC by PC, its effect on power spectra combined coherently over 7--9 nights. Compared with direction-dependent calibration and peeling, the approach differs in five respects: (i) no direction-dependent gain solutions are required for the subtraction, only one spectrum per source, which leaves a faint signal unchanged (Section~\ref{sec:inj}); (ii) the source spectrum is fitted independently for each snapshot, absorbing the time and frequency dependence of the primary beam without a beam model; (iii) the extended morphology of sources such as Fornax~A is included through a fixed component model; (iv) the method works when only a few percent of the baselines provide geometric separability in delay, or none at all, using a direct fit against a model of the field; and (v) the original visibilities are kept and each subtraction is recorded in a few fitted spectra, so that the cleaned data, per source or in any combination, can be regenerated without refitting. 
Section~\ref{sec:data} describes the data, Section~\ref{sec:method} the filter, Section~\ref{sec:ps} the power-spectrum diagnostics, Section~\ref{sec:inj} the signal injection and recovery tests, Section~\ref{sec:results} the results, and Section~\ref{sec:discussion} the implications for drift-scan analyses such as the TTGE.

\section{Data}\label{sec:data}

\subsection{Observations}

Project G0031 observed a zenith drift scan at declination $-26.7^\circ$ with the Phase~II Compact configuration (128 tiles, baselines 8--741~m) on ten consecutive nights, 2016 October 3--12, at 154.24~MHz central frequency and 30.72~MHz bandwidth. Each night consists of 165 consecutive 2-min snapshots. The first and last are calibrator scans phased on 3C444 and Pictor~A; the remaining 163 are phased to the zenith at their mid-time and define PCs $0.5^\circ$ apart, labelled $\alpha = -10.5^\circ$ to $70.5^\circ$; the zenith right ascension of each snapshot lies within $0.25^\circ$ of its label ($-10.73^\circ$ to $70.54^\circ$ on October~12; Figure~\ref{fig:sky}). The same PCs repeat at the same sidereal times every night.

We obtained the data from the MWA All-Sky Virtual Observatory (ASVO) as measurement sets with the ASVO direction-independent (DI) calibration applied, averaged to 10~s and 40~kHz (11 time steps, 768 channels). The channels at the edges and centre of each 1.28~MHz coarse channel (1--4, 17 and 29--32 of 32) are flagged \citep{Sarkar2026}.

\subsection{Selection}

\begin{figure*}
\centering\includegraphics[width=0.85\linewidth]{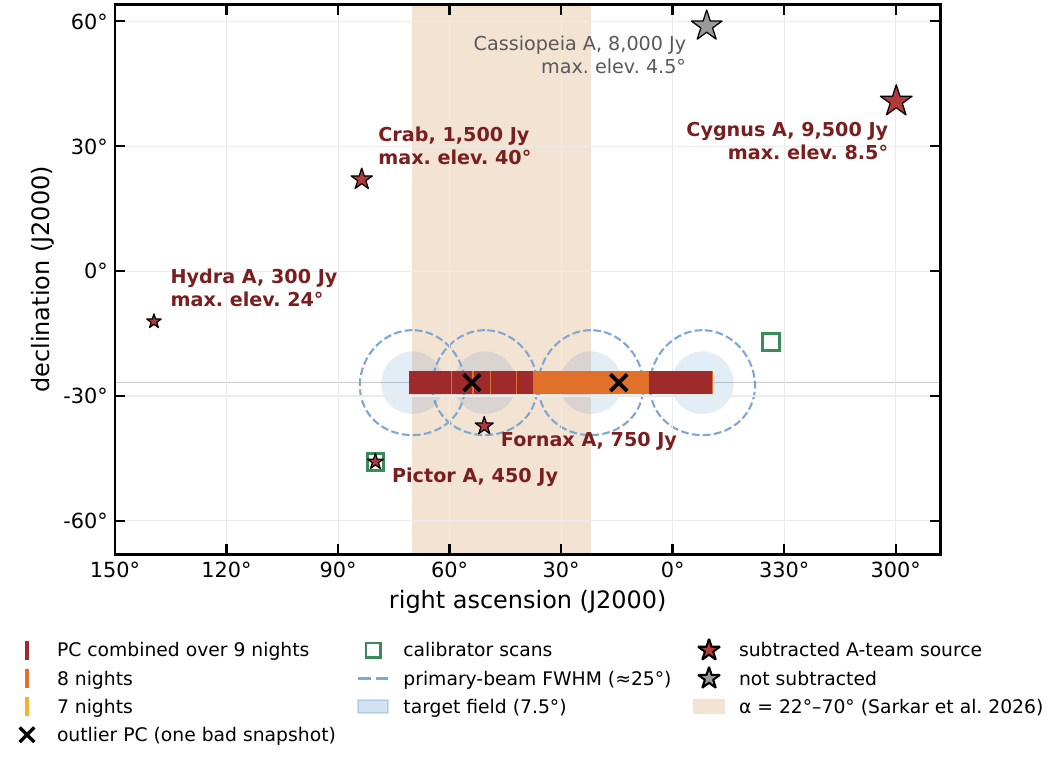}
\caption{The G0031 drift scan on the sky. Ticks along the zenith declination: the 163 PCs, coloured by the number of nights combined (7, 8 or 9); crosses: the two outlier PCs excluded from the power-spectrum statistics; squares: calibrator scans. Dashed circles: approximate primary-beam FWHM ($\approx 25^\circ$) at four PCs; blue discs: the $7.5^\circ$ target field. Stars: the A-team sources with their flux densities at $\approx 150$~MHz; the five removed here are in red, with their maximum elevation where low. The shaded band is $\alpha = 22^\circ$--$70^\circ$, excluded in \citet{Sarkar2026}.\label{fig:sky}}
\end{figure*}

We used every PC of every night. For each PC and night we took the snapshot whose zenith right ascension is closest to $\alpha$ (within $0.25^\circ$). Of the $163 \times 10 = 1630$ possible snapshots, 1391 are used. The ASVO preprocessing fails for most of October~3, including after a second request, and October~8 lacks part of the early drift; one snapshot has 112 of 128 tiles flagged and five have more than 90\% of their data flagged (93.8--100\%), and these were excluded. The 1391 snapshots give 7 nights for 4 PCs, 8 nights for 68 PCs and 9 nights for 91 PCs (Table~\ref{tab:data}, Figure~\ref{fig:sky}). We also use the complete October~12 night, processed first, to show the behaviour of the method along the drift (Section~\ref{sec:results}).

Two PCs, at $\alpha = 14.5^\circ$ and $54^\circ$, have coherent power-spectrum limits one to three orders of magnitude above those of their neighbours, caused by a strong systematic in one of their snapshots. We show their fitted fluxes but exclude them from the power-spectrum statistics; removing the offending snapshot will restore them.

\begin{deluxetable}{ll}
\tablecaption{Data used in this work.\label{tab:data}}
\tablehead{\colhead{Item} & \colhead{Value}}
\startdata
Project, array & G0031, MWA Phase II Compact (128 tiles) \\
Frequency & 154.24 MHz centre, 30.72 MHz band \\
Resolution & 10 s $\times$ 40 kHz, 2-min snapshots \\
Calibration & ASVO direction-independent \\
Nights & 2016 October 3--12 \\
PCs & 163, $\alpha = -10.5^\circ$ to $70.5^\circ$, $0.5^\circ$ apart \\
Snapshots used & 1391 of 1630 \\
Nights per PC & 7 (4 PCs), 8 (68 PCs), 9 (91 PCs) \\
\enddata
\end{deluxetable}

\subsection{Which sources matter}

During the drift Fornax~A is between $10^\circ$ and $52^\circ$ from the PC (it is closest at $\alpha \approx 50^\circ$) and Pictor~A between $20^\circ$ and $70^\circ$, entering the main lobe only at the end of the night. The Crab is above $10^\circ$ elevation for $\alpha \gtrsim 18^\circ$ but always more than $50^\circ$ from the zenith, Hydra~A rises to $24^\circ$ elevation at $\alpha \gtrsim 55^\circ$, and Cygnus~A is at most $8.5^\circ$ above the horizon at the very start of the drift. Centaurus~A, Virgo~A and Hercules~A are below the horizon throughout, and Cassiopeia~A never exceeds $4.5^\circ$ elevation. We therefore remove Fornax~A, Pictor~A, the Crab, Hydra~A and Cygnus~A.

\section{The delay-fringe-rate filter}\label{sec:method}

\subsection{Principle}\label{sec:principle}

On a baseline $\mathbf{b}$, a source in direction $\hat{s}$ contributes to the visibility a phase $\exp(-2\pi i \nu \tau_s)$ with geometric delay $\tau_s = \mathbf{b}\cdot\hat{s}/c$ \citep{Thompson2017}. In the delay spectrum $\tilde V_b(\tau) = \int V_b(\nu)\,W(\nu)\,e^{2\pi i \nu \tau}\,d\nu$ the source appears near $\tau_s$, broadened by its intrinsic and instrumental chromaticity, while emission from a target field of angular radius $\theta_{\rm f}$ around the phase centre occupies $|\tau| \lesssim (b/c)\sin\theta_{\rm f}$. In the same way, as the sky rotates, the source's phase changes at a fringe rate $f_s = (\nu/c)\,d(\mathbf{b}\cdot\hat{s})/dt$ that differs from the fringe rates of the field.

We call a baseline separable for a source when its delay (or fringe rate) lies outside the range spanned by the field by more than three times the resolution of a smooth window, $\sigma_\tau$ (or $\sigma_f$). On such baselines a window centred on the source isolates its emission,
\begin{equation}
D_b(\nu) = \mathcal{F}^{-1}\!\left[\,W_\tau(\tau-\tau_{s,b})\,\tilde V_b(\tau)\right],
\label{eq:filter}
\end{equation}
and the field is suppressed. On long baselines and over long integrations, as for the uGMRT \citep{Gupta2017,BanerjeeDFR}, most baselines are separable and the filtered data can be subtracted directly. We refer to this as the hybrid mode: filtered data on separable baselines, a source model on the others.

\begin{figure*}
\centering\includegraphics[width=0.85\linewidth]{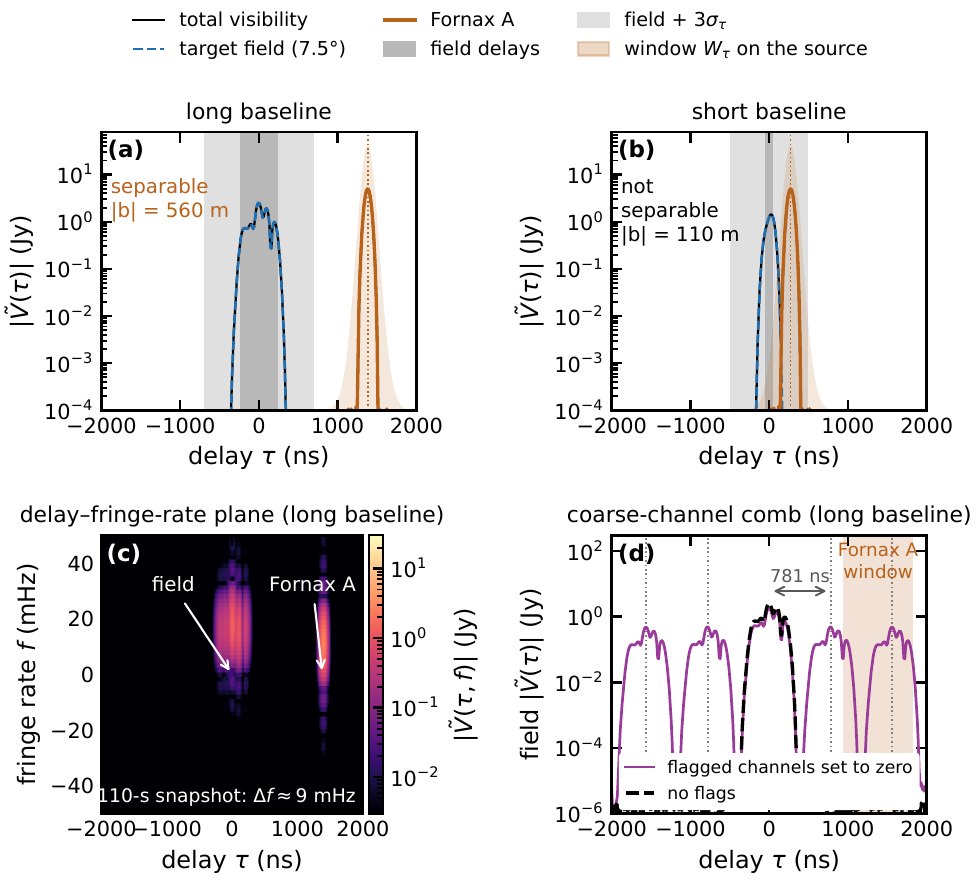}
\caption{The delay/fringe-rate filter on simulated MWA Phase~II compact baselines (110-s snapshot, 768 channels of 40~kHz at 154~MHz, PC at $\alpha=-5^\circ$). The target field is 300 sources within $7.5^\circ$ of the PC (25~Jy in total, apparent); Fornax~A is a 5-Jy point source $52^\circ$ away, as in the first sidelobe. (a, b) Delay spectra $|\tilde V(\tau)|$ of the field (dashed), Fornax~A (orange) and their sum (black) on a 560-m and a 110-m baseline oriented towards the source. Dark grey: delays of the target field, $|\tau| \leq (b/c)\sin 7.5^\circ$; light grey: the same broadened by $3\sigma_\tau$ with $\sigma_\tau = 150$~ns; shaded orange: the window $W_\tau$ centred on the source delay. The source is separable on the long baseline only. (c) Delay--fringe-rate amplitude for the 560-m baseline: with a fringe-rate resolution of $\approx 9$~mHz, source and field are separated only in delay. (d) Delay spectrum of the field alone on the same baseline, with the 9 flagged fine channels of each 1.28-MHz coarse channel set to zero (purple) and with no flags (black dashed). Without flags the field is confined to $|\tau| \lesssim 400$~ns and falls by more than four orders of magnitude outside it; with the flags, copies of the field appear every 781~ns (dotted lines) at $\approx 10$--$20\%$ of its peak, one of them inside the Fornax~A window. This is why only a source model is subtracted on MWA data (Section~\ref{sec:model}).\label{fig:schematic}}
\end{figure*}

Figure~\ref{fig:schematic} illustrates the principle on two simulated baselines of the MWA Phase~II compact array in a 110-s, 30.72-MHz snapshot at $\alpha = -5^\circ$, with Fornax~A in the first sidelobe, $52^\circ$ from the PC. On a 560-m baseline (panel a) the source appears at $\tau_s \approx 1.4~\mu$s, well outside the delays of the target field, and a window $W_\tau$ centred on it isolates its emission; on a 110-m baseline (panel b) the source falls within the field delays and cannot be isolated. Fringe rate gives no additional separation in a single snapshot (panel c), and the flagged channels at the coarse-channel edges replicate the field every 781~ns in delay (panel d), so that on some baselines a copy of the field falls in the source window.

\subsection{Separability on the MWA Phase II compact array}

\begin{figure*}
\centering\includegraphics[width=0.85\linewidth]{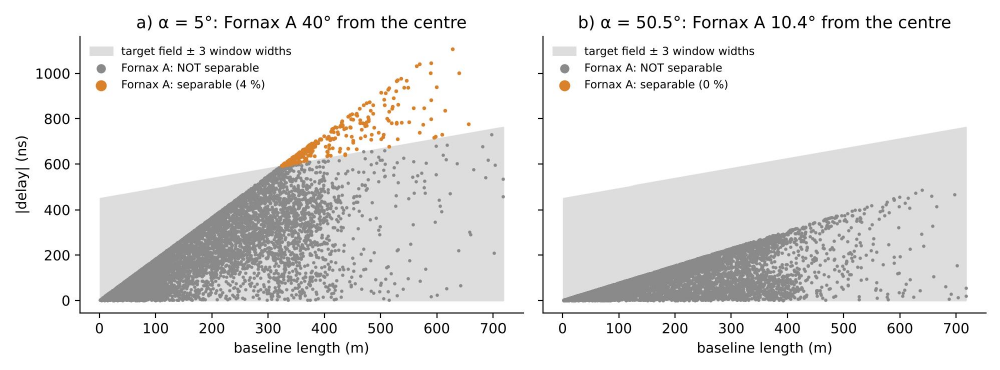}
\caption{Absolute delay of Fornax~A against baseline length for one snapshot at $\alpha = 5^\circ$ (left) and $\alpha = 50.5^\circ$ (right). The grey band is the delay range of the target field broadened by three window widths; orange points are baselines on which Fornax~A is separable.\label{fig:sep}}
\end{figure*}

\begin{figure*}
\centering\includegraphics[width=0.85\linewidth]{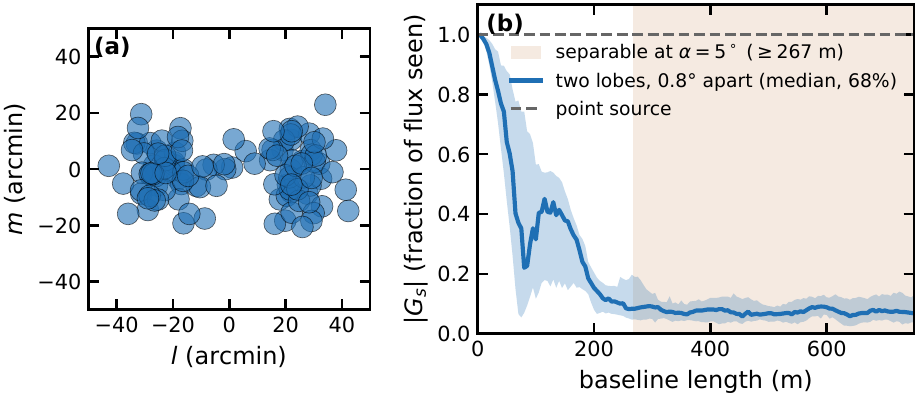}
\caption{(a) A Fornax-like two-lobed source (Gaussian lobes of $\sigma = 0.15^\circ$, $0.8^\circ$ apart) represented by components, the symbol size proportional to the weight $w_k$. (b) Fraction of its total flux seen by a baseline, $|G_s|$, against baseline length at 154~MHz: median (line) and 16th--84th percentiles (band) over 300 random baseline orientations at each length, compared with a point source, which has $|G_s| = 1$ on every baseline (dashed line). On a baseline along the line joining the lobes, the extra path between them reaches half a wavelength at $b \approx \lambda/2\theta_{\rm sep} \approx 70$~m, where their fringes cancel, and $|G_s|$ oscillates with length; on a baseline perpendicular to it the lobes stay in phase. The resolved width of each lobe makes $|G_s|$ fall on all baselines beyond $\approx 100$~m. The shaded range shows the baselines on which Fornax~A is separable at $\alpha = 5^\circ$; there a typical baseline sees only 10--20\% of the flux, which a point-source model would miss.\label{fig:shape}}
\end{figure*}

For the compact MWA array the situation is very different (Figure~\ref{fig:sep}). We adopt $\sigma_\tau = 150$~ns and $\theta_{\rm f} = 7.5^\circ$, the radius of the TTGE taper \citep{Sarkar2026}. Fornax~A is separable on 12\% of the baselines at the start of the night, when it is $52^\circ$ from the PC, on 4--5\% at $\alpha = 5^\circ$--$11^\circ$, and on none once it is within $\approx 20^\circ$ of the PC. The fringe-rate resolution of a 110-s snapshot, $\approx 9$~mHz, is too coarse to help. Moreover, Fornax~A is resolved on most baselines longer than $\approx 100$~m (Figure~\ref{fig:shape}), so the long separable baselines see only a small fraction of its flux. Two extensions are therefore needed: a model of the source shape, and a way to measure its flux where no baseline is separable.

\subsection{Source model with a fitted spectrum}\label{sec:model}

We write the visibilities of source $s$ as
\begin{equation}
V_s(\mathbf{u},\nu) = S_s(\nu)\,G_s(\mathbf{u},\nu),
\end{equation}
\begin{equation}
G_s = \sum_k w_k \exp\!\left[2\pi i\,\frac{\nu}{c}\left(u\,l_k + v\,m_k + w\,(n_k - 1)\right)\right],
\label{eq:shape}
\end{equation}
where $(l_k, m_k, n_k)$ are the direction cosines of component $k$ relative to the phase centre \citep{Smirnov2011} and the weights $w_k$ sum to unity; a point source has a single component. The components fix only the shape. The total apparent spectrum $S_s(\nu)$, which includes the primary beam at the source position and any mean direction-dependent gain, is measured from each snapshot by least-squares projection,
\begin{equation}
\hat S_s(\nu) = \frac{\sum_{b,t} G_s^{*}\, D}{\sum_{b,t} |G_s|^2},
\label{eq:fit}
\end{equation}
iterated over sources so that each fit uses data from which the others have been removed, and followed by a fourth-order polynomial fit in frequency. Only the model $\hat S_s G_s$ is subtracted, from every baseline (model mode); the original data are kept. On separable baselines $D$ is the filtered visibility of Eq.~(\ref{eq:filter}), so that $D \simeq S_s G_s$ and the projection is unbiased by the field; $G_s$ accounts for the small fraction of the flux that these baselines see.

We do not use the hybrid mode on MWA data. The flagged channels at the edges and centre of every coarse channel imprint a comb on the delay spectrum, with copies of each field source every 781~ns, and on some baselines these copies fall in the source window. Subtracting the filtered data then removes field emission; in a controlled test the subtracted image correlated with the field at $+0.42$, compared with $+0.01$ in model mode.

\subsection{Direct fit against a field model}\label{sec:direct}

When fewer than 6\% of the baselines are separable, we measure $S_s$ with $D = V_{\rm data} - V_{\rm field}$ on all baselines longer than 20~m, where $V_{\rm field}$ is a model of the target field. The field model is a multiscale CLEAN \citep{Offringa2014,Offringa2017} of the snapshot itself over $100^\circ \times 100^\circ$ ($3000 \times 3000$ pixels of $2'$, eight output channels, a third-order spectral polynomial, automatic masking at 4$\sigma$ and thresholding at 2.5$\sigma$, major-cycle gain 0.6), with Fornax~A and Pictor~A masked within $40'$, predicted into the visibilities. Without a field model the direct fit is biased by the field's own structure at the source position.

The 6\% threshold was set empirically. With 1--6\% separable baselines the separable fit of Fornax~A scattered by $\approx\pm2$~Jy from one PC to the next and, in two PCs with 1.1--1.3\% separable baselines, added power to the spectrum; the direct fit is good to $\approx \pm 0.7$~Jy in a single snapshot. Pictor~A follows the same rule. Fitted only on its few separable (long) baselines at the end of the night, its flux was underestimated by a factor $\approx 2$, consistent with Pictor~A being partly resolved, and at $\alpha \geq 66.5^\circ$ no baseline separates it at all.

\subsection{Sources and outputs}

Fornax~A is described by 85 components, obtained by merging, on a $5'$ grid within $40'$, the model of a multiscale CLEAN of nine $\alpha = 50.5^\circ$ snapshots phase-shifted to Fornax~A. Pictor~A, the Crab, Hydra~A and Cygnus~A are point sources. Fornax~A and Pictor~A are fitted jointly and subtracted first. The Crab, Hydra~A and Cygnus~A are fitted on their separable baselines in the Fornax~A- and Pictor~A-subtracted data, where they are above $10^\circ$ elevation (above the horizon for Cygnus~A) and separable on at least 6\% of the baselines; where they are not, they are left in the data.

Because the model is linear in the fitted spectra, each source's subtraction can be written separately. For every snapshot we store the fitted spectra and form, without refitting, the data with each source removed alone (Fornax~A, Pictor~A, the Crab, Hydra~A, Cygnus~A), with Fornax~A and Pictor~A removed, and with all five removed. The fitted spectra, a few kilobytes per snapshot, fully describe the subtraction: the cleaned visibilities can be regenerated from the ASVO data in minutes, a useful property for archival and shared analyses.

\section{Power-spectrum diagnostics}\label{sec:ps}

To quantify the effect of the subtraction independently of any particular EoR estimator, we compute delay power spectra per baseline from pseudo-Stokes~I visibilities, with flagged channels interpolated, a Blackman--Harris window and the \citet{Planck2020} cosmology ($z = 8.21$). The noise bias is avoided by cross-multiplying the delay spectra of adjacent 10-s steps on the same baseline,
\begin{equation}
P(\kperp,\kpar) \propto \mathrm{Re}\,\big\langle \tilde V_b(\tau, t)\,\tilde V_b^{*}(\tau, t+\Delta t) \big\rangle ,
\end{equation}
since over 10~s the sky in the fixed beam and the baseline coordinates change negligibly while the noise is independent. For each PC the snapshots of all nights are rotated to the phase centre of the first night (offsets $\lesssim 1'$) and combined either coherently, by averaging the visibilities, or incoherently, by averaging the power. On simulated noise the estimator is unbiased and the coherent noise falls as $\sqrt{N}$.

We report the fraction of the total power removed, $1 - \sum P_{\rm sub}/\sum P_{\rm data}$, in four regions: $\kpar < 0.1$, 0.1--0.3 and 0.3--1.0 times the horizon line, and the EoR window above it. Unlike the median of the cell-by-cell ratio, the total power is additive between sources up to cross terms between their models: with $f_i = 1 - P(D - M_i)/P(D)$ for source $i$ alone and $f_{\rm all} = 1 - P(D - \sum_i M_i)/P(D)$, the difference $f_{\rm all} - \sum_i f_i = -2\sum_{i<j}{\rm Re}\langle M_i, M_j\rangle / P(D)$ is set by the overlap of the source models in each region of the $(\kperp,\kpar)$ plane, and is small when the sources occupy different delays. We estimate the uncertainty of each removed fraction from the scatter between neighbouring PCs. Adjacent PCs are $0.5^\circ$ apart and observed in different snapshots with independent noise, while the sky in the primary beam changes little; for each PC we take the residuals of the fraction about a running median over seven PCs and use 1.4826 times their median absolute deviation within $\pm 5$ PCs, scaled by $(1 + 1/7)^{1/2}$ for the uncertainty of the median. This captures the thermal noise and the snapshot-to-snapshot variations of the fit, but not systematic errors common to neighbouring PCs, such as the calibration scale or the source shape model. We also compute $2\sigma$ upper limits on $\Delta^2(k)$ from the EoR window. This estimator averages baselines incoherently and is much less sensitive than gridded estimators such as the TTGE \citep{Chatterjee2024}; we use it for the relative effect of the subtraction, not for absolute limits.

\section{Signal injection and recovery}\label{sec:inj}

A subtraction that fits only one spectrum per source and snapshot is not expected to remove a faint, statistically fluctuating 21-cm signal, but this must be shown. We therefore injected a simulated signal into real snapshots, applied the complete procedure, and measured how much of the signal survives, before deriving the upper limits of Section~\ref{sec:results}, so that any loss could be corrected in them.

\subsection{Method}

We used the October~12 snapshots at seven PCs that cover every mode of the method: $\alpha = -8.2^\circ$ (fit on separable baselines), and $4.8^\circ$, $21.9^\circ$, $37.9^\circ$, $50.5^\circ$, $62.0^\circ$ and $70.0^\circ$ (direct fit with the field model; Pictor~A is also fitted directly at the last two). We used two injected signals. The first has a flat power spectrum: an independent Gaussian random field in each channel. The second has $P(k) \propto k^{-2}$: a three-dimensional Gaussian random field on a cube in $(l, m, \nu)$, whose Fourier transform is weighted by $k^{-1}$ with $k = (\kperp^2 + \kpar^2)^{1/2}$ computed at the band centre ($z = 8.2$) with the conversions of Section~\ref{sec:ps}, so that it is smooth in frequency and concentrated at low $\kpar$ and on short baselines, where the sources and the field model also are. In both cases the field is tapered by a Gaussian primary beam of FWHM $25^\circ \times (154~{\rm MHz}/\nu)$, Fourier transformed and interpolated to the baselines of the snapshot (neglecting the $w$ term), and normalised to an rms of 1~Jy per visibility. For each snapshot we ran the complete procedure of Section~\ref{sec:method}, including the source separation, the CLEAN field model where it is needed, the fit of Fornax~A and Pictor~A, and the fit of the Crab, Hydra~A and Cygnus~A, twice: on the data $D$, giving $D_{\rm sub}$, and on $D + A\,S$, giving $(D + A S)_{\rm sub}$, for amplitudes $A = 1$, 10 and 100~Jy and two independent realisations of $S$. The difference $S_{\rm out} = (D + A S)_{\rm sub} - D_{\rm sub}$ contains only what the procedure did to the signal: the sky, the sources and the noise cancel, so the test is noise-free. With $S_{\rm in} = A S$ and the delay transform, flagging, window and $k$ binning of Section~\ref{sec:ps}, we compute in each $(\kperp,\kpar)$ cell the transfer function and the fraction of the signal power absorbed or altered,
\begin{equation}
T = \frac{\sum {\rm Re}\,[\tilde S_{\rm out}\tilde S_{\rm in}^{*}]}{\sum |\tilde S_{\rm in}|^2},
\qquad
L = \frac{\sum |\tilde S_{\rm out} - \tilde S_{\rm in}|^2}{\sum |\tilde S_{\rm in}|^2},
\end{equation}
where the sums run over baselines, time steps and realisations; $T = 1$ and $L = 0$ mean that the signal passes unchanged. We also compare the fitted source spectra with and without the signal.

\subsection{Results}

\begin{figure*}
\centering\includegraphics[width=0.85\linewidth]{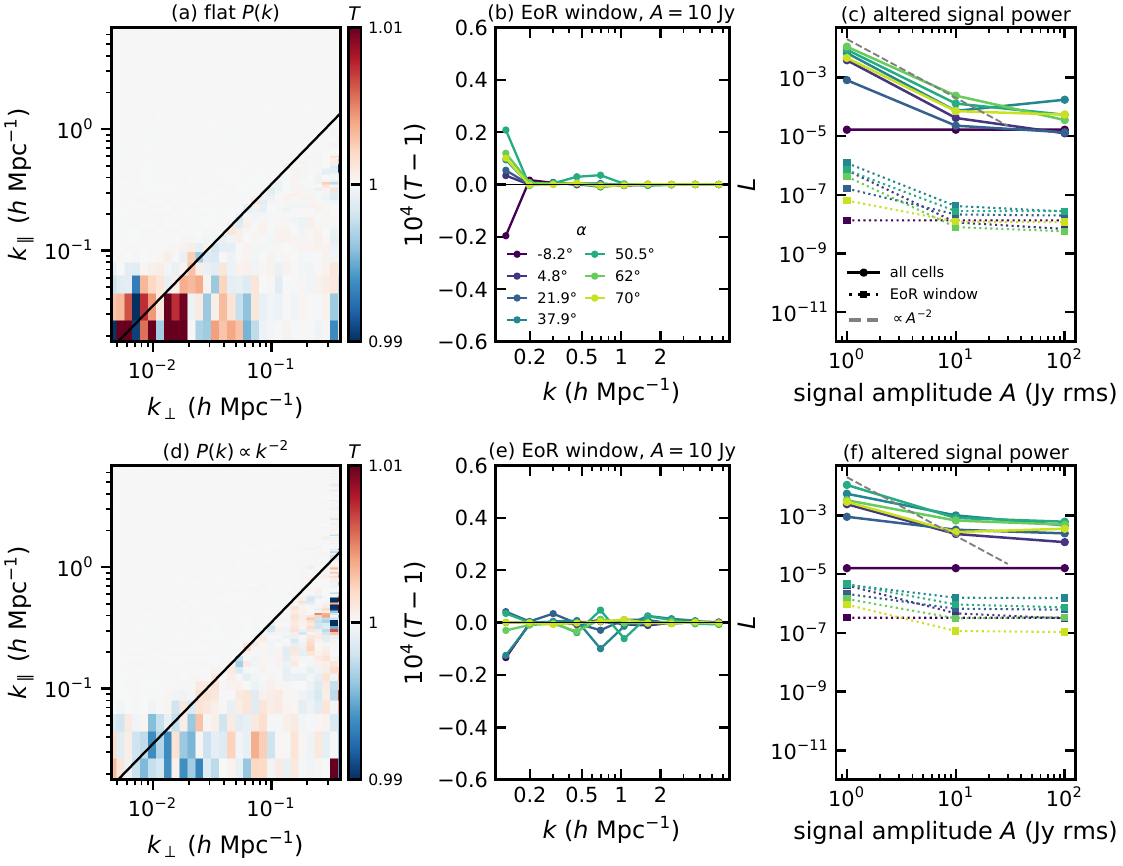}
\caption{Signal injection and recovery for a flat power spectrum (top, a--c) and $P(k) \propto k^{-2}$ (bottom, d--f). (a, d) Transfer function $T$ in the $(\kperp,\kpar)$ plane at $\alpha = 50.5^\circ$ for $A = 10$~Jy, all five sources subtracted; the black line is the horizon. Deviations of up to 1\% are confined to the cells at the lowest $\kpar$; for $k^{-2}$ they are mostly $T < 1$. (b, e) $T - 1$ in spherical bins of the EoR window for the seven PCs at $A = 10$~Jy, in units of $10^{-4}$. (c, f) Fraction of the signal power absorbed or altered, $L$, over all cells (solid) and in the EoR window (dotted), against signal amplitude; the dashed line shows $L \propto A^{-2}$, the behaviour of a perturbation independent of the signal. For $k^{-2}$, $L$ over all cells levels off at $A \geq 10$~Jy: a small loss proportional to the signal, below the horizon only.\label{fig:inj}}
\end{figure*}

The results are summarised in Table~\ref{tab:inj} and Figure~\ref{fig:inj}.

\paragraph{Flat power spectrum.} In the EoR window the transfer function is unity to better than $10^{-4}$ at every PC, amplitude and $k$ (Figure~\ref{fig:inj}b), and at most $1.2 \times 10^{-6}$ of the signal power is altered. Below the horizon line, $|1 - T| \leq 0.05\%$ in every region for $A \geq 10$~Jy.

At the separable PC the procedure is exactly linear: $L = 1.6 \times 10^{-5}$ for all three amplitudes. At the PCs with a field model, $L$ over all cells is 0.08--1.1\% at $A = 1$~Jy and falls approximately as $A^{-2}$, to $\leq 2.4 \times 10^{-4}$ at 10~Jy and $\leq 1.7 \times 10^{-4}$ at 100~Jy (Figure~\ref{fig:inj}c); correspondingly $|1 - T|$ below the horizon reaches 0.26\% only at $A = 1$~Jy. A loss that grows with the signal would behave in the opposite way. This is the non-linear response of CLEAN: any change of the input slightly changes the field model, by an amount independent of the signal and uncorrelated with it. It is confined to the cells at the lowest $\kpar$ (Figure~\ref{fig:inj}a) and corresponds to an rms of $\lesssim 0.1$~Jy per visibility over all cells and $\lesssim 1$~mJy in the EoR window, four orders of magnitude below the thermal noise of a visibility (10--20~Jy in 40~kHz and 10~s). It therefore adds a negligible variance and no bias.

The fitted spectra respond to the signal on the baselines used in the fit. At the separable PC the change of the Fornax~A spectrum is exactly proportional to the signal, 0.006--0.011~Jy per Jy of signal rms. At the PCs with a field model it consists of the same CLEAN floor, 0.05--0.23~Jy independent of $A$, and a linear part of 0.004--0.02~Jy per Jy; for Fornax~A in the main lobe (88--434~Jy) this is $\leq 0.05\%$ at $A = 1$~Jy and $\leq 1\%$ at 100~Jy. Because one spectrum per source is fitted to thousands of baselines, the component of the signal that the fit absorbs carries a negligible fraction of its power, as the values of $L$ show. Since $T$ is measured cell by cell, a correction for signal loss would divide the power in each cell of the EoR window by $T$; with $|1-T| < 10^{-4}$ this changes the upper limits of Section~\ref{sec:results} by less than 0.01\%, so the limits are given without a correction.

The steep spectrum (power spectrum $\propto k^{-2}$) gives the same result in the EoR window: $T$ is unity to better than $10^{-4}$ at every PC, amplitude and $k$ (Figure~\ref{fig:inj}e; the largest deviation in a spherical bin is $1.3 \times 10^{-5}$), and at most $4.6 \times 10^{-6}$ of the signal power there is altered. At the separable PC the procedure is again exactly linear, with $L = 1.6 \times 10^{-5}$ at all amplitudes. The main difference is below the horizon at the PCs with a field model. There $L$ no longer falls as $A^{-2}$ but levels off at $1$--$6 \times 10^{-4}$ for $A = 10$--100~Jy, and $T$ is 0.1--0.2\% below unity in the wedge regions (Table~\ref{tab:inj}, Figure~\ref{fig:inj}d,f), compared with $\leq 0.05\%$ for the flat spectrum. The part of $L$ that does not decrease with $A$ is proportional to the signal: it is a genuine, if small, loss. A signal concentrated at low $\kpar$ on short baselines resembles the smooth spectra fitted to the sources on those baselines, so a small fraction of it is absorbed into the fitted spectra; correspondingly, their linear response is 2--4 times larger than for the flat spectrum, 0.02--0.04~Jy per Jy of signal rms ($\leq 1\%$ of Fornax~A in the main lobe at $A = 100$~Jy). This loss is confined to the wedge, which is excluded from the limits, and does not reach the EoR window, so no correction is needed for either spectrum.

\begin{deluxetable*}{llccccccc}
\tabletypesize{\small}
\tablecaption{Signal injection and recovery: transfer of a simulated signal with a flat power spectrum and with $P(k) \propto k^{-2}$ through the complete subtraction (all five sources), two realisations per PC.\label{tab:inj}}
\tablehead{\colhead{PC} & \colhead{Fit} & \multicolumn{2}{c}{max $|1-T|$ below horizon (\%)} & \colhead{$|1-T|$} & \colhead{max $L$} & \multicolumn{3}{c}{$L$, all cells} \\
\colhead{} & \colhead{} & \colhead{$A = 1$~Jy} & \colhead{$A = 10, 100$~Jy} & \colhead{EoR window} & \colhead{EoR window} & \colhead{$A=1$~Jy} & \colhead{$A=10$~Jy} & \colhead{$A=100$~Jy}}
\startdata
\multicolumn{9}{c}{\textit{Flat power spectrum}} \\
$-8.2^\circ$ & separable & 0.01 & 0.01 & $<10^{-4}$ & $1.3\times10^{-8}$ & $1.6\times10^{-5}$ & $1.6\times10^{-5}$ & $1.6\times10^{-5}$ \\
$4.8^\circ$ & direct & 0.26 & 0.01 & $<10^{-4}$ & $6.8\times10^{-7}$ & $3.8\times10^{-3}$ & $4.1\times10^{-5}$ & $1.2\times10^{-5}$ \\
$21.9^\circ$ & direct & 0.14 & 0.01 & $<10^{-4}$ & $1.6\times10^{-7}$ & $8.0\times10^{-4}$ & $2.2\times10^{-5}$ & $1.3\times10^{-5}$ \\
$37.9^\circ$ & direct & 0.06 & 0.04 & $<10^{-4}$ & $1.2\times10^{-6}$ & $6.7\times10^{-3}$ & $7.2\times10^{-5}$ & $1.7\times10^{-4}$ \\
$50.5^\circ$ & direct & 0.21 & 0.05 & $<10^{-4}$ & $6.9\times10^{-7}$ & $8.7\times10^{-3}$ & $1.3\times10^{-4}$ & $5.3\times10^{-5}$ \\
$62^\circ$ & direct & 0.15 & 0.04 & $<10^{-4}$ & $4.2\times10^{-7}$ & $1.1\times10^{-2}$ & $2.4\times10^{-4}$ & $3.5\times10^{-5}$ \\
$70^\circ$ & direct & 0.16 & 0.02 & $<10^{-4}$ & $6.4\times10^{-8}$ & $4.6\times10^{-3}$ & $7.0\times10^{-5}$ & $5.4\times10^{-5}$ \\
\hline
\multicolumn{9}{c}{\textit{Power spectrum $\propto k^{-2}$}} \\
$-8.2^\circ$ & separable & 0.01 & 0.01 & $<10^{-4}$ & $3.3\times10^{-7}$ & $1.6\times10^{-5}$ & $1.6\times10^{-5}$ & $1.6\times10^{-5}$ \\
$4.8^\circ$ & direct & 0.22 & 0.06 & $<10^{-4}$ & $4.2\times10^{-6}$ & $2.4\times10^{-3}$ & $2.3\times10^{-4}$ & $1.2\times10^{-4}$ \\
$21.9^\circ$ & direct & 0.21 & 0.12 & $<10^{-4}$ & $2.1\times10^{-6}$ & $9.0\times10^{-4}$ & $3.2\times10^{-4}$ & $2.4\times10^{-4}$ \\
$37.9^\circ$ & direct & 0.35 & 0.18 & $<10^{-4}$ & $4.4\times10^{-6}$ & $5.4\times10^{-3}$ & $1.0\times10^{-3}$ & $4.6\times10^{-4}$ \\
$50.5^\circ$ & direct & 0.62 & 0.21 & $<10^{-4}$ & $4.6\times10^{-6}$ & $1.1\times10^{-2}$ & $8.2\times10^{-4}$ & $6.1\times10^{-4}$ \\
$62^\circ$ & direct & 0.09 & 0.15 & $<10^{-4}$ & $1.4\times10^{-6}$ & $3.3\times10^{-3}$ & $6.7\times10^{-4}$ & $4.8\times10^{-4}$ \\
$70^\circ$ & direct & 0.46 & 0.18 & $<10^{-4}$ & $9.1\times10^{-7}$ & $2.9\times10^{-3}$ & $2.7\times10^{-4}$ & $3.5\times10^{-4}$ \\
\enddata
\tablecomments{$A$: rms of the injected signal per visibility. ``Below horizon'': the regions $\kpar < 0.1$, 0.1--0.3 and 0.3--1.0 times the horizon line. The values for Fornax~A and Pictor~A alone are nearly identical.}
\end{deluxetable*}

\section{Results}\label{sec:results}

\subsection{Fitted fluxes}\label{sec:flux}

\begin{figure}
\centering\includegraphics[width=0.85\linewidth]{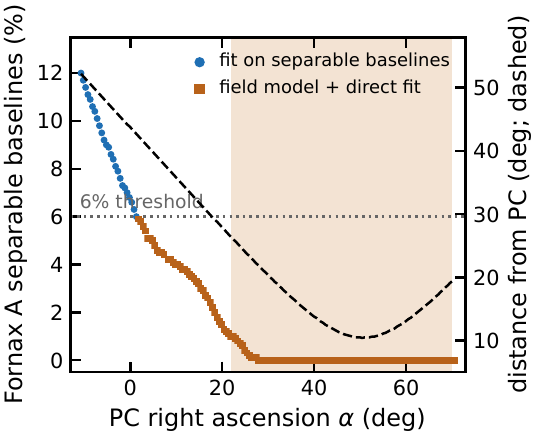}
\caption{October 12: fraction of baselines on which Fornax~A is separable at each PC, the method used (circles: separable fit; squares: direct fit with a field model, below 6\%) and the distance of Fornax~A from the PC (dashed).\label{fig:method}}
\end{figure}

\begin{figure}
\centering\includegraphics[width=0.85\linewidth]{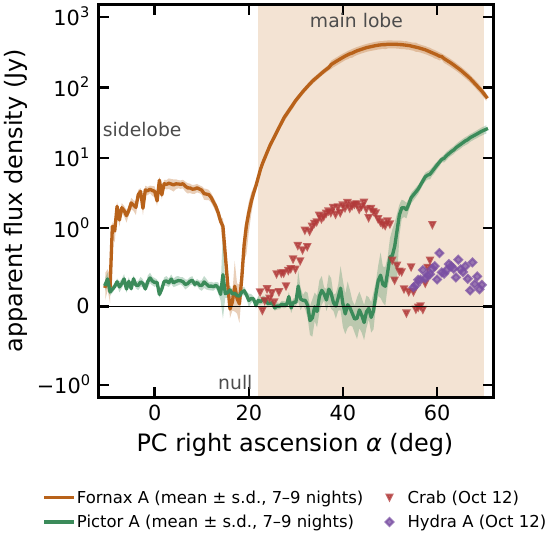}
\caption{Fitted apparent fluxes at 154~MHz. Lines and bands: mean and standard deviation over 7--9 nights at each of the 163 PCs for Fornax~A and Pictor~A; points: the Crab and Hydra~A on October~12. Fornax~A follows the primary beam through the first sidelobe, the null and the main lobe; Pictor~A rises as it enters the main lobe at the end of the drift.\label{fig:flux}}
\end{figure}

Figure~\ref{fig:method} shows, for October~12, the separability of Fornax~A across the night and the resulting method: the separable fit for the 25 PCs at $\alpha \lesssim 1^\circ$ and the direct fit for the others. The fitted fluxes (Figure~\ref{fig:flux}) are a test of the method that does not involve any power spectrum. Averaged over the 7--9 nights of each PC, the apparent flux of Fornax~A follows the primary-beam response continuously as the source drifts: it peaks at $4.8 \pm 0.6$~Jy in the first sidelobe ($\alpha = 1^\circ$, mean $\pm$ s.d. over nights), falls to $-0.03 \pm 0.11$~Jy at the first null ($\alpha = 16^\circ$), and reaches $410 \pm 52$~Jy in the main lobe at $\alpha = 50.5^\circ$, where it is $10^\circ$ from the PC. The method switch at 6\% separable baselines leaves no discontinuity. Pictor~A is $\leq 0.4$~Jy for $\alpha < 50^\circ$ and rises from 2.2~Jy at $\alpha = 54^\circ$ to $25.5 \pm 3.5$~Jy at $70.5^\circ$. On October~12 the Crab is fitted at up to 2.3~Jy, Hydra~A at up to 0.7~Jy, and Cygnus~A at 0.07--0.7~Jy near the start of the drift.

Wherever Fornax~A ($> 20$~Jy) or Pictor~A ($> 5$~Jy) is bright, the night-to-night scatter of its flux is 9--15\% (median 13\%), nearly the same fraction at all PCs and for both sources. This is much larger than the single-snapshot fitting uncertainty and points to night-to-night differences in the amplitude calibration, which the per-snapshot fit absorbs.

\subsection{Images}

\begin{figure*}
\centering\includegraphics[width=0.85\linewidth]{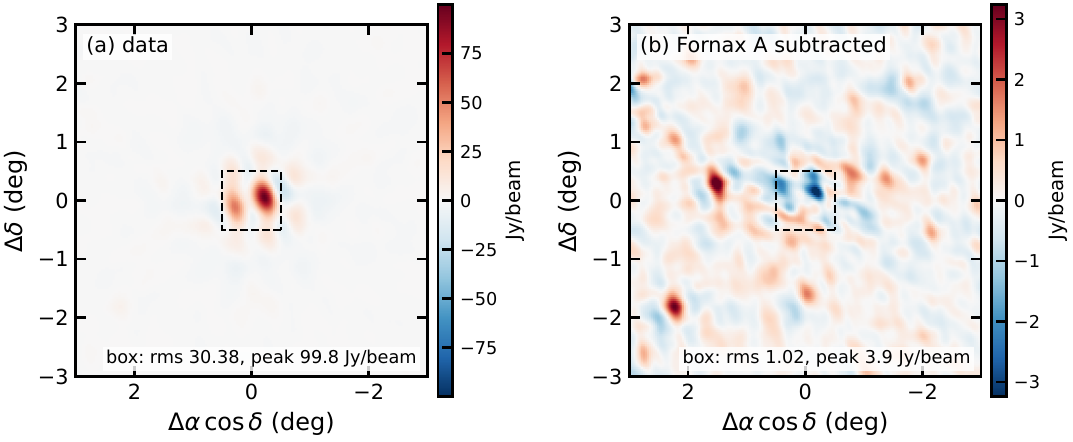}
\caption{Fornax~A at $\alpha = 50.5^\circ$ in one 2-min snapshot (obsid 1159641584): dirty images, $6^\circ \times 6^\circ$, (a) before and (b) after subtraction, each on its own colour scale (note the factor of $\approx 30$ between them). In the dashed $1^\circ \times 1^\circ$ box around Fornax~A the rms falls from 30.4 to 1.0~Jy~beam$^{-1}$ ($-29.5$~dB) and the peak from 99.8 to 3.9~Jy~beam$^{-1}$; the residual at the position of Fornax~A is comparable to the other structure in the field (unrelated sources and sidelobes of the dirty beam).\label{fig:image}}
\end{figure*}

At $\alpha = 50.5^\circ$ Fornax~A dominates the dirty image of a single snapshot, with a peak of $\approx 100$~Jy~beam$^{-1}$. After subtraction the rms in a box around it falls from 14.7 to 0.67~Jy~beam$^{-1}$, a reduction of 27~dB (Figure~\ref{fig:image}).

\subsection{Coherent power spectra, source by source}

\begin{figure*}[p]
\centering\includegraphics[width=0.85\linewidth]{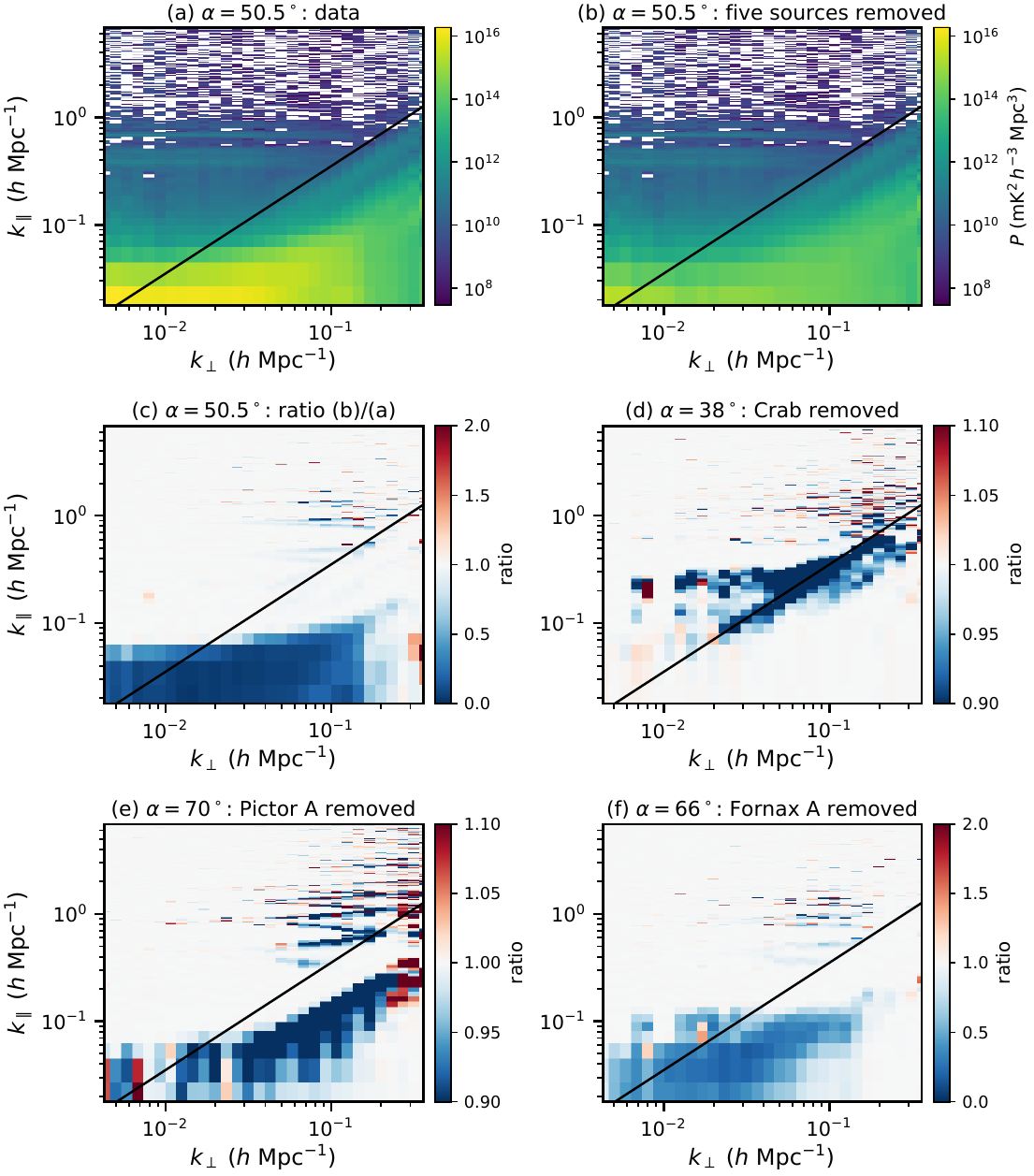}
\caption{Coherent cylindrical power spectra (8--9 nights). (a, b) Data and data with all five sources removed at $\alpha = 50.5^\circ$, on the same colour scale; (c) their ratio. (d--f) Ratio for a single source removed: the Crab at $\alpha = 38^\circ$, Pictor~A at $70^\circ$ (both on a 0.9--1.1 scale) and Fornax~A at $66^\circ$ (0--2 scale). The black line is the horizon; the scattered cells high above it are noise-dominated.\label{fig:cyl}}
\end{figure*}

\begin{figure*}
\centering\includegraphics[width=0.85\linewidth]{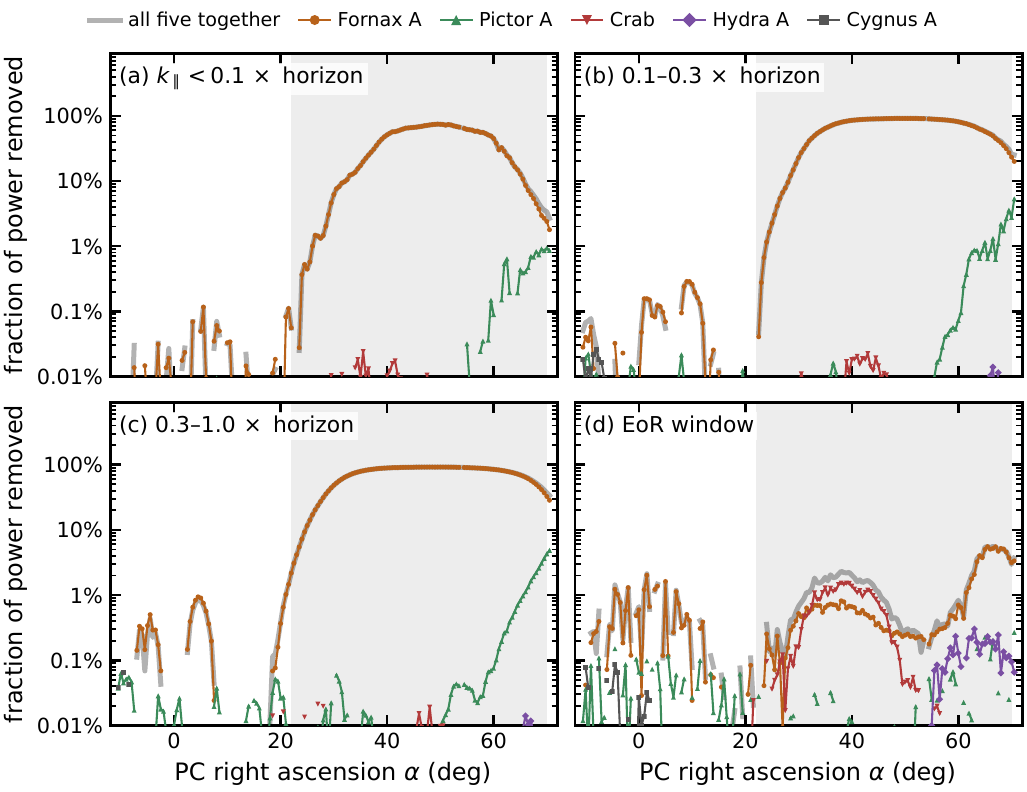}
\caption{Fraction of the coherent power removed by each source alone (coloured lines) and by all five together (grey line), in four regions of the $(\kperp,\kpar)$ plane, at each of the 161 PCs used for the power-spectrum statistics; logarithmic scale. Gaps are PCs where a source removes no power, and the two outlier PCs. Grey band: $\alpha = 22^\circ$--$70^\circ$. Fornax~A dominates below the horizon; in the EoR window the Crab dominates at $\alpha \approx 32^\circ$--$46^\circ$, and Hydra~A and Pictor~A contribute at the end of the drift.\label{fig:frac}}
\end{figure*}

Figure~\ref{fig:cyl} shows examples of the coherent cylindrical power spectra and Figure~\ref{fig:frac} the fraction of the power each source removes at every PC; Table~\ref{tab:frac} gives the numbers at selected PCs.

\emph{Fornax~A} dominates. Its removed fraction rises steadily from $\alpha \approx 22^\circ$ and is largest at $\alpha \approx 48^\circ$--$51^\circ$, where it removes up to 75\% of the power at $\kpar < 0.1$ times the horizon ($\alpha = 49.5^\circ$), 91\% at 0.1--0.3 times the horizon ($\alpha = 48.5^\circ$) and 92\% at 0.3--1.0 times the horizon ($\alpha = 50.5^\circ$). Over $\alpha = 34^\circ$--$66^\circ$ it removes more than 50\% of the power in the 0.1--1.0 zones at every PC. The removed power fills the low-$\kpar$ region and follows the wedge up to $\kperp \approx 0.15$--$0.2\,h$~Mpc$^{-1}$ (Figure~\ref{fig:cyl}c). The 0.1--0.3 zone is affected at smaller $\alpha$ than the lowest zone, as expected: further from the PC, the delay of Fornax~A is a larger fraction of the horizon delay. In the first sidelobe ($\alpha \lesssim 10^\circ$) it removes 0.1--1\% of the wedge power and up to 2\% above the wedge.

\emph{Pictor~A} contributes more than 0.1\% only at $\alpha \gtrsim 60^\circ$, removing up to 5.3\% at 0.1--0.3 and 4.9\% at 0.3--1.0 times the horizon at $\alpha = 70.5^\circ$, in a band of intermediate $\kpar$ (Figure~\ref{fig:cyl}e).

\emph{The Crab} acts in a thin band along the horizon line (Figure~\ref{fig:cyl}d), as expected for a source low in the sky. It removes more than 0.5\% of the power in the EoR window at every PC from $\alpha = 32^\circ$ to $46^\circ$, up to 1.5\% at $38^\circ$, more than Fornax~A there, and less than 0.03\% below the horizon line.

\emph{Hydra~A} removes up to 0.3\% of the EoR-window power at $\alpha \approx 55^\circ$--$70^\circ$, and \emph{Cygnus~A} up to 0.08\%, only at the start of the drift; neither removes more than 0.07\% in the wedge.

The fractions are additive: at every PC and in every region, the power removed with all five sources together equals the sum of the single-source fractions to within 0.004, and in most cases to within 0.001 (Figure~\ref{fig:frac}). These differences measure the cross terms between the source models (Section~\ref{sec:ps}), which are therefore negligible: the five sources lie at different delays on almost every baseline. The statistical uncertainties of the fractions below the horizon line are below 0.1 percentage points at 95\% of the PCs: the fractions vary smoothly from PC to PC (Figure~\ref{fig:frac}). In the EoR window they are 0.03 percentage points (median) at $\alpha \geq 22^\circ$ and 0.2 at $\alpha < 22^\circ$, up to 0.9 in the first sidelobe of Fornax~A, where the removed power is small and the cells are noise dominated (Table~\ref{tab:frac}). Some fractions are slightly negative, e.g.\ $-0.1\%$ for Pictor~A at $\alpha = 5^\circ$ and $-0.12 \pm 0.06\%$ for the Crab at $58^\circ$ (Table~\ref{tab:frac}). A negative value means that the power increased after subtraction: the subtracted model $M$ removes $2\,{\rm Re}\langle D, M\rangle - |M|^2$, which is negative when the fitted model does not match the true response of a faint source. In the EoR window the negative values are mostly consistent with zero: over all sources and PCs, only three lie more than $3\sigma$ below zero, by at most 0.2 percentage points. Below the horizon line the increases are systematic, as they persist over neighbouring PCs, but small: at most 0.09 percentage points for Pictor~A (in its far sidelobes, $\alpha \lesssim 12^\circ$) and 0.6 percentage points for Fornax~A at 0.3--1.0 times the horizon in its first sidelobe and near the null ($\alpha \lesssim 2^\circ$ and $8^\circ$--$18^\circ$), where its apparent flux is below 5~Jy. They mark the level at which the source model, rather than the noise, limits the subtraction of faint sources. Combined with the fact that each source's model comes from the same fit, this shows that the sources are removed independently and that the per-source decomposition is meaningful. At the clean PCs ($\alpha < 22^\circ$) the subtraction changes the wedge power by less than 1.5\% at every PC.

\begin{deluxetable*}{lcccccccc}
\tablecaption{Percentage of the coherent power removed at selected PCs.\label{tab:frac}}
\tablehead{\colhead{PC} & \multicolumn{4}{c}{Fornax A} & \colhead{Pictor A} & \colhead{Crab} & \multicolumn{2}{c}{All five} \\
\colhead{} & \colhead{$<0.1$} & \colhead{0.1--0.3} & \colhead{0.3--1.0} & \colhead{EoR} & \colhead{0.3--1.0} & \colhead{EoR} & \colhead{$<0.1$} & \colhead{EoR}}
\startdata
$5^\circ$ & $0.0$ & $0.1$ & $0.9$ & $1.62 \pm 0.88$ & $-0.1$ & $0.00 \pm 0.01$ & $0.1$ & $1.51 \pm 0.85$ \\
$30^\circ$ & $6.2$ & $22.8$ & $48.5$ & $0.52 \pm 0.04$ & $0.0$ & $0.16 \pm 0.01$ & $6.2$ & $0.68 \pm 0.01$ \\
$38^\circ$ & $35.1$ & $79.8$ & $86.8$ & $0.82 \pm 0.03$ & $0.0$ & $1.53 \pm 0.10$ & $35.1$ & $2.32 \pm 0.06$ \\
$42^\circ$ & $58.6$ & $88.0$ & $90.3$ & $0.58 \pm 0.02$ & $0.0$ & $0.94 \pm 0.01$ & $58.6$ & $1.55 \pm 0.06$ \\
$50.5^\circ$ & $73.6$ & $91.0$ & $92.2$ & $0.25 \pm 0.01$ & $0.0$ & $0.05 \pm 0.01$ & $73.6$ & $0.30 \pm 0.01$ \\
$58^\circ$ & $55.7$ & $85.8$ & $87.9$ & $0.37 \pm 0.01$ & $0.0$ & $-0.12 \pm 0.06$ & $55.7$ & $0.34 \pm 0.03$ \\
$62^\circ$ & $28.6$ & $73.2$ & $80.5$ & $1.30 \pm 0.01$ & $0.3$ & $0.00 \pm 0.01$ & $29.1$ & $1.53 \pm 0.03$ \\
$66^\circ$ & $8.5$ & $52.2$ & $64.2$ & $5.06 \pm 0.43$ & $1.1$ & $0.00 \pm 0.01$ & $9.0$ & $5.35 \pm 0.16$ \\
$70^\circ$ & $2.4$ & $23.2$ & $32.6$ & $3.14 \pm 0.36$ & $4.3$ & $0.00 \pm 0.01$ & $3.4$ & $2.96 \pm 0.18$ \\
\hline
Maximum & 74.5 & 91.3 & 92.2 & $5.54 \pm 0.15$ & 4.9 & $1.53 \pm 0.10$ & 74.5 & $5.58 \pm 0.16$ \\
at $\alpha$ & $49.5^\circ$ & $48.5^\circ$ & $50.5^\circ$ & $65.5^\circ$ & $70.5^\circ$ & $38^\circ$ & $49.5^\circ$ & $66.5^\circ$ \\
\enddata
\tablecomments{Regions in units of the horizon line ($\kpar < 0.1$, 0.1--0.3, 0.3--1.0 times the horizon) and the EoR window above it. The last two rows give the maximum over the 161 PCs. Hydra~A and Cygnus~A remove $\leq 0.3\%$ in every region. Uncertainties (Section~\ref{sec:ps}) are given for the EoR window; for the regions below the horizon line they are below 0.1 percentage points at 95\% of the PCs (0.35 at the maximum at $\kpar < 0.1$ times the horizon). Negative values are small increases of the power after subtraction (Section~\ref{sec:results})}
\end{deluxetable*}

\subsection{EoR window and \texorpdfstring{$\Delta^2$}{Delta2} limits}

The median of the cell-by-cell ratio in the EoR window is 1.000 at every PC: most of those cells are noise dominated. The total EoR-window power, however, falls with all five sources removed by a median of 0.9\% over the contaminated range ($\alpha \geq 22^\circ$), significant at more than $3\sigma$ at 93\% of these PCs, and by more than 1\% at half of those PCs, up to $5.58 \pm 0.16\%$ at $\alpha = 66.5^\circ$ (mostly Fornax~A); 2.3\% at $38^\circ$ is mostly the Crab. At the clean PCs the median is 0.1\%, with up to 2\% at $\alpha \approx 0^\circ$--$5^\circ$, where Fornax~A is in the first sidelobe. This is foreground power leaking above the wedge, concentrated in the cells just above the horizon line, which the subtraction removes.

To quantify the effect on the limits, we average the coherent cylindrical power spectrum over the EoR window into spherical bins of $k = (\kperp^2 + \kpar^2)^{1/2}$. Only cells with $\kpar$ more than $0.05\,h$~Mpc$^{-1}$ above the horizon line and $\kpar \geq 0.1\,h$~Mpc$^{-1}$ are used, excluding the cells within $\pm 1.5$ bins of the harmonics of the 1.28-MHz coarse channels. The cells are combined with inverse-variance weights, where the variance of each cell is the empirical scatter of its (time pair, baseline) samples divided by their number; the error of the spherical bin, $\sigma_P$, is increased by $\sqrt{\kappa} \approx 1.7$ to account for the correlation between adjacent $\kpar$ cells introduced by the frequency window ($\kappa = \sum_d \rho_d^2$, with $\rho_d$ the correlation between delay bins $d$ apart). With $\Delta^2(k) = k^3 P(k)/2\pi^2$ and $\sigma_{\Delta^2} = k^3\sigma_P/2\pi^2$, the $2\sigma$ upper limit is $\Delta^2_{\rm UL} = \max(\Delta^2, 0) + 2\sigma_{\Delta^2}$, computed in the same way with and without subtraction. These limits are meant to compare the two cases, not to compete with the published TTGE limits, and no correction for signal loss is applied, as the injection test shows that none is needed (Section~\ref{sec:inj}).

\begin{figure*}
\centering\includegraphics[width=0.85\linewidth]{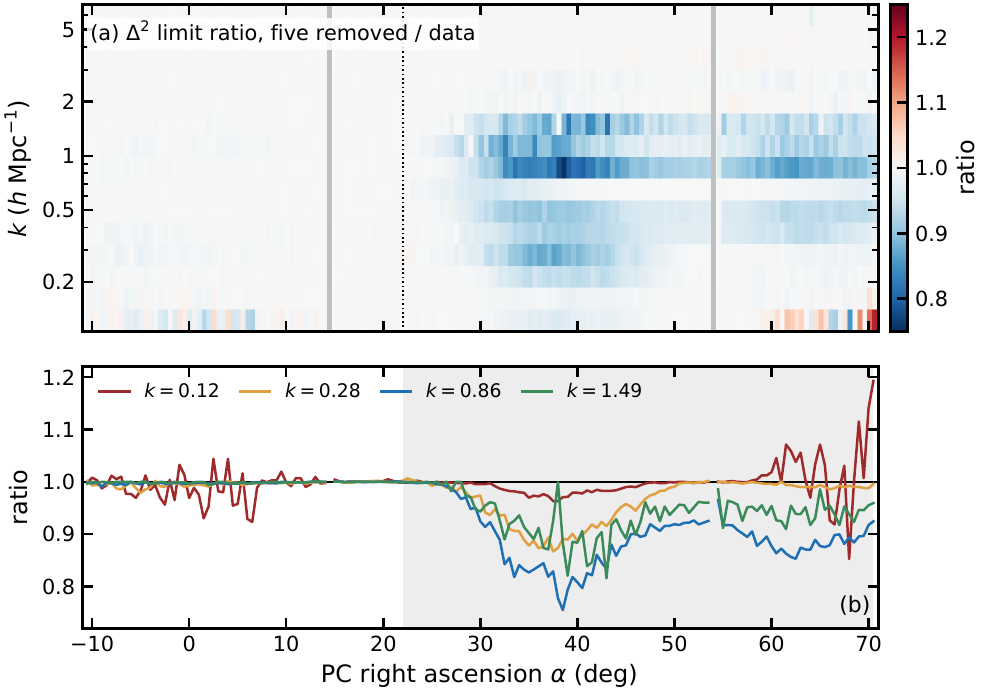}
\caption{Ratio of the coherent $2\sigma$ upper limits on $\Delta^2(k)$ with all five sources removed to those of the data; a ratio below unity means a tighter limit. (a) Ratio as a function of PC and $k$; grey columns are the two outlier PCs and the dotted line marks $\alpha = 22^\circ$. (b) The ratio at four $k$ values. At $\alpha < 22^\circ$ the ratios stay close to unity: the subtraction neither adds power nor biases the limits where little is removed. At $\alpha = 22^\circ$--$70^\circ$ the limits tighten at $0.3 \lesssim k \lesssim 1.5\,h\,{\rm Mpc}^{-1}$, by up to 25\% at $k = 0.86\,h\,{\rm Mpc}^{-1}$ near $\alpha = 38^\circ$, where the Crab also contributes; in the lowest $k$ bin the limit increases at the end of the drift.\label{fig:d2}}
\end{figure*}

The $\Delta^2$ upper limits improve accordingly (Figure~\ref{fig:d2}). In the contaminated range, 87\% of the PCs improve by more than 5\% in at least one $k$ bin. The improvement is concentrated at $k \approx 0.3$--$1.5\,h$~Mpc$^{-1}$; at $k = 0.86\,h$~Mpc$^{-1}$ the median ratio over these PCs is 0.90, and the largest improvement is 25\% (ratio 0.755) at $\alpha = 38.5^\circ$. These are limits from our diagnostic estimator, used to compare the data with and without subtraction; they are not TTGE limits, and the improvement in a TTGE analysis will depend on its taper and weighting. The improvement follows the removed power: it is largest at $\alpha \approx 34^\circ$--$42^\circ$, where both Fornax~A and the Crab contribute, and weaker at $\alpha \approx 45^\circ$--$55^\circ$, where Fornax~A is closest to the PC and its residual power stays at low $\kpar$. At $k \gtrsim 2\,h$~Mpc$^{-1}$ the limits are noise-dominated and unchanged. At the clean PCs the limits change by less than 2\% at 70\% of the PCs and by at most 8\% (in the lowest $k$ bin). In the lowest bin ($k = 0.12\,h$~Mpc$^{-1}$), however, the limit increases at $\alpha \geq 60^\circ$ by 3--19\%, most at $70.5^\circ$, where Fornax~A is $14^\circ$--$20^\circ$ from the PC and Pictor~A enters the main lobe. We attribute this to the residual of a fixed-shape source model at the largest scales (Section~\ref{sec:limits}).

\subsection{Coherent and incoherent combination}

The coherent combinations show slightly larger effects than the incoherent ones, as the noise is lower: at $\alpha = 50.5^\circ$ the subtraction removes 73.6\% of the low-$\kpar$ power coherently and 68.8\% incoherently; at $\alpha = 66^\circ$ it removes 5.4\% and 2.9\% of the EoR-window power. The subtraction is consistent from night to night, so the coherent average preserves the improvement.

\section{Discussion}\label{sec:discussion}

\subsection{Relevance for drift-scan estimators}

The filter removes from the visibilities the sources that dominate the foreground wedge in the G0031 drift, before gridding or tapering, and records each subtraction. Its output can be used directly by any visibility-based estimator. For the TTGE analysis of \citet{Sarkar2026}, in which the PCs at $\alpha \approx 22^\circ$--$70^\circ$ are excluded because Fornax~A dominates the angular power spectrum $D_\ell$, the relevant quantities are the power at low $\kpar$, where $D_\ell$ is dominated by the brightest sources, and the leakage into the EoR window. Our results, now for every PC of the drift, show that Fornax~A accounts for most of the low-$\kpar$ power throughout this range, that its removal is repeatable from night to night, and that the EoR window is not degraded but cleaned of 1--5\% leakage at about half of these PCs. Whether the subtraction is sufficient for these PCs to enter the TTGE limits depends on the residual level in the gridded and tapered power spectrum, which is more sensitive than the diagnostics used here. A direct test would be to compute $D_\ell(\alpha)$ and the TTGE power spectrum from the subtracted visibilities.

Two features make the method convenient for such a combination. First, the original data are kept and every subtraction is described by a few fitted spectra, so cleaned visibilities can be regenerated for any subset of sources and PCs. Second, the per-source outputs allow the contribution of each source to be assessed separately: for G0031, Fornax~A matters for most of the contaminated range, Pictor~A only at the end of the drift, and the Crab mainly in the EoR window near the wedge edge, while Hydra~A and Cygnus~A can be neglected.

\subsection{Limitations}\label{sec:limits}

\paragraph{Fixed source shape.} A single fitted spectrum with a fixed shape cannot follow the variation of the primary beam across a resolved source. This is the most likely cause of the residuals at the longest baselines and the lowest $k$ bin at $\alpha = 62^\circ$ and $70^\circ$, where Fornax~A is $14^\circ$--$20^\circ$ from the PC and the beam gradient across it is largest. Weighting the components by a fully embedded element beam model at each PC, and a component model for Pictor~A, should reduce these residuals.

\paragraph{Calibration.} The measurement sets were produced by the MWA ASVO with \textsc{Birli} (v0.21.0), which applies cable-length, digital-gain and PFB corrections, AOFlagger flagging with the default MWA strategy \citep{Offringa2012}, and the direction-independent calibration solution from the MWA calibration database closest in time to each observation, derived from a calibrator observation and transferred to the drift snapshots. Night-to-night differences in this amplitude scale appear as the scatter of the fitted fluxes (median 13\%, Section~\ref{sec:flux}), the same for Fornax~A and Pictor~A at all PCs, and are absorbed by the per-snapshot fit. Calibrating each snapshot with a sky model that includes Fornax~A and Pictor~A and the same beam model as the subtraction would make the fitted fluxes directly comparable between nights and with catalogue values. Ratios with and without subtraction are largely insensitive to the calibration. Because the filter fits only one spectrum per source and snapshot, rather than DD gains per antenna, it avoids the signal suppression that unconstrained DD calibration can cause \citep{Patil2016,Sardarabadi2019,Mevius2022}; the injection test of Section~\ref{sec:inj} confirms this, with a transfer function of unity to better than $10^{-4}$ in the EoR window for both a flat and a $k^{-2}$ power spectrum; for $k^{-2}$ a loss of 0.1--0.2\% remains in the wedge.

\paragraph{Field model.} The direct fit relies on a field model built from each snapshot, which needs a stable deconvolution; we use a conservative major-cycle gain after occasional divergences. The field-model CLEAN dominates the computing time. As a PC sees the same sky at the same sidereal time on every night, one field model per PC could serve all nights.

\paragraph{Coverage and outliers.} The analysis covers every PC of the drift on every available night. Processing the 1391 snapshots took $\approx 4$ days on 4--8 nodes of 32 cores, at $\approx 16$~GB of disk per snapshot while it is processed and a few megabytes per PC for the products. Two PCs ($\alpha = 14.5^\circ$ and $54^\circ$) are dominated by a systematic in one of their snapshots, which a per-snapshot quality check before combination would catch; October~3 is largely unavailable from the archive.

\section{Conclusions}\label{sec:conclusions}

We have presented a delay-fringe-rate filter for removing bright off-axis sources from MWA Phase~II drift-scan visibilities and applied it to five A-team sources, Fornax~A, Pictor~A, the Crab, Hydra~A and Cygnus~A, in every snapshot of the G0031 observations: 1391 snapshots covering 163 PCs on ten nights, combined coherently over 7--9 nights per PC.

The method rests on one idea: fix the shape of each bright source and fit only its apparent spectrum, independently in every snapshot. This replaces direction-dependent gains per antenna by a single complex spectrum per source, constrained by thousands of baselines, so that the subtraction has few free parameters and needs no beam model, as the per-snapshot spectrum absorbs the primary beam at the source position. On the compact array Fornax~A is separable from the target field on 0--12\% of the baselines, and on none once it is within $\approx 20^\circ$ of the PC. We therefore combine three elements: a delay-fringe-rate filter on the separable baselines; a fixed component model of the extended source, without which the long separable baselines would recover only 10--20\% of its flux; and a direct fit against a CLEAN model of the field where fewer than 6\% of the baselines are separable. Only the source model is subtracted, because the flagged channels of every coarse channel replicate the field every 781~ns in delay and subtracting the filtered data would remove field emission.

The fitted flux of Fornax~A traces the primary beam continuously through the first sidelobe, the null and the main lobe, peaking at $410 \pm 52$~Jy, with no discontinuity where the method switches and a median night-to-night scatter of 13\%. Where it is in the main lobe, Fornax~A accounts for up to 75\% of the coherent power at $\kpar < 0.1$ times the horizon and 91--92\% at 0.1--1.0 times the horizon, and for more than half of the power at 0.1--1.0 times the horizon over $\alpha = 34^\circ$--$66^\circ$. Pictor~A (up to 5\%) matters only at the end of the drift and the Crab (up to 1.5\%) only in the EoR window near the wedge edge; Hydra~A and Cygnus~A are minor. The contributions of the five sources add up to within 0.4 percentage points, so each can be assessed separately. The clean PCs are unchanged, while in the contaminated range the subtraction removes 1--5\% foreground leakage above the wedge and tightens the $\Delta^2$ limits by up to 25\% at $k \approx 0.9\,h$~Mpc$^{-1}$.

The effect on the 21-cm signal was measured before the limits were derived, with a noise-free injection test in which the data with and without a simulated signal pass through the complete procedure and are differenced. For both a flat and a $k^{-2}$ power spectrum the transfer function in the EoR window is unity to better than $10^{-4}$, so no correction for signal loss is needed. Below the horizon the non-linear CLEAN field model adds a perturbation that is independent of the signal and far below the noise, and for the $k^{-2}$ spectrum, whose power is concentrated where the source spectra are fitted, the transfer function falls by 0.1--0.2\%.

Because the model is linear in the fitted spectra, each subtraction is fully described by a few kilobytes per snapshot. The original data are kept, and cleaned visibilities, with any one source or any combination removed, can be regenerated from the archive without refitting. They can be used by any power-spectrum estimator, including a TTGE analysis of the PCs that Fornax~A currently excludes.

\begin{acknowledgments}
AG acknowledges the Inter-University Centre for Astronomy and Astrophysics (IUCAA), Pune, for support through its Associateship Programme and for providing access to the computational facilities used in this work. The author used Claude Opus 5.5 to assist with code development; the author reviewed and verified all the code and takes full responsibility for the content of this paper. This scientific work uses data obtained from Inyarrimanha Ilgari Bundara, the CSIRO Murchison Radio-astronomy Observatory. The author acknowledges the Wajarri Yamaji People as the Traditional Owners and native title holders of the observatory site. Support for the operation of the MWA is provided by the Australian Government (NCRIS), under a contract to Curtin University administered by Astronomy Australia Limited. The MWA Phase II upgrade project was supported by Australian Research Council LIEF grant LE160100031 and the Dunlap Institute for Astronomy and Astrophysics at the University of Toronto. The author acknowledges the Pawsey Supercomputing Centre, which is supported by the Western Australian and Australian Governments. The MWA data were obtained through the MWA All-Sky Virtual Observatory (ASVO).
\end{acknowledgments}

\bibliography{main}{}
\bibliographystyle{aasjournalv7}

\end{document}